# Physical-spin vortex reconstruction in topological skyrmion-crystal magnons

Doried Ghader[*1] and Bilal Jabakhanji[1]

[1] College of Engineering and Technology, American University of the Middle East, Egaila 54200, Kuwait
*Contact author: doried.ghader@aum.edu.kw

## Abstract

The topology of a magnon band does not by itself determine its physical-spin vortices, isolated zeros around which the transverse spin expectation has nonzero winding in momentum space. We derive a local rule for vortex indices and band assignments on either side of a simple touching. When exactly two pseudospin directions of the crossing pair give zero transverse spin, each defines a ray in momentum–field space. If both rays have nonzero field components, the index of each approaching vortex is the product of the lower-band Berry charge, a field-orientation sign and a sign fixed by the projected spin geometry. The rule distinguishes reciprocal exchange of equal-index vortices from transfer of a vortex–antivortex pair with zero net index, and it extends under the same conditions to two projected Hermitian observable components in other smooth two-level systems. In a fixed-period, site-centered ferromagnetic skyrmion crystal, we evaluate the one-magnon spin with the local ordering directions held fixed at each field. Microscopic bosonic Bogoliubov–de Gennes calculations realize both classes and confirm the nontrivial pair transfer predicted at off-center touchings. At a higher-charge inversion, joint projection of the Hamiltonian and spin operators reveals how virtual mixing with a third mode selects the winding of the cubic coupling and strongly enhances a transverse-spin coefficient. Vortices can also reorganize where the bands remain separated. Harmonic-selective cancellation among atomic-site spin contributions produces windings of +7 and −5. Near a finite-momentum avoided crossing, the six off-center vortices that account for the winding difference between the inner (+1) and outer (+7) contours persist when the harmonic shift is removed. Gapped valley reconstructions precede the corner inversion, and a twofold-symmetry-protected bifurcation at a zone-edge midpoint requires negative-norm contributions to the spin derivative, even though positive-norm modes dominate its field dependence. These mechanisms lie beyond the information carried by band Chern numbers.

## **I. Introduction**

The topology of magnon bands connects Berry geometry to transverse thermal transport [1,2] and chiral edge propagation [3], forming a broad area of topological magnonics [4,5]. Magnetic skyrmion crystals (SkXs), experimentally established in chiral magnets [6,7], provide a setting in which the topology of the magnetic order in real space and the topology of the collective excitations in momentum space coexist. Their characteristic collective modes have been investigated theoretically and experimentally [8–11]. The emergent fields of noncollinear textures influence magnon spin and heat transport [12–14]. In ferromagnetic SkXs, spin-wave calculations predict Chern bands and field-controlled inversions [15–17]. The magnetic lattice, skyrmion size, and interactions further enrich the spectral topology [18–20]. Polarized inelastic neutron scattering on MnSi provides evidence for emergent magnon Landau levels [21], and thermal Hall measurements reveal signatures of skyrmion-induced magnon topology in an insulating magnet [22]. However, spectral Berry geometry alone does not determine the physical spin angular momentum carried by the excitations.

In a collinear ferromagnet with conserved spin along the ordering axis, each conventional magnon reduces the spin projection by one quantum. In harmonic spin-wave theory of a noncollinear magnet, the particle and hole amplitudes of a magnon determine how strongly each local ordering direction contributes to its physical spin. Both the magnitude and direction of this spin can vary with momentum. Its contribution to spin transport also depends on magnon occupations, dynamics, and possible spin torques. For example, opposite-spin magnons in a collinear antiferromagnet can carry a transverse spin current even when the thermal Hall current vanishes [23,24]. Okuma [25] established the one-magnon spin formalism, identified momentum-space spin vortices in noncollinear antiferromagnets, and derived their total-index sum rule. Effective pseudospin descriptions further clarify momentum-dependent magnon spin and permit Rashba–Dresselhaus-like textures in antiferromagnets [26,27]. In the following, the spin expectation of an added quasiparticle is distinguished from the coherent oscillatory displacement used to identify collective skyrmion modes. A transverse-spin zero need not be a zero of the full spin, and its local index need not equal the band Chern number. In the site-centered skyrmion crystal studied here, two nearly flat bands both have zero Chern number, yet their transverse-spin windings on the same $\Gamma$-centered contour are $+1$ at 11.5 T and $-5$ at 16.4 T.

The distinction between observable and spectral topology also arises outside magnonics. Electronic spin-expectation textures can undergo topological changes without closing a bulk energy gap [28,29]. The motion and merging of optical radiation-polarization zeros likewise produce higher winding structures [30–32]. Zhang et al. and Ochiai describe related interband motion of optical polarization singularities near degeneracies, including index rearrangements and conservation of total vorticity in specific examples [33,34]. The remaining problem is to predict, from the local Hamiltonian and projected spin operators, the index of each approaching transverse-spin zero and its energy branch on either side of a simple touching. Equally important is the microscopic explanation of spin-zero reconstruction in regions where the magnon bands remain separated.

We address both problems in a triangular-lattice ferromagnetic Néel SkX using microscopic bosonic Bogoliubov–de Gennes (BdG) theory. We follow the field-induced contraction of skyrmions at fixed density within a site-centered, sixfold-symmetric family, using a common harmonic stabilization prescription. The reference and numerical tests are described in Sec. II and the Supplemental Material [35]. The spectrum exhibits successive zone-center inversions and separate satellite and corner transitions. Simultaneously reducing the Hamiltonian and physical-spin matrices reveals virtual coupling through a third mode that selects the winding of a higher-order touching and enhances the projected spin response. The microscopic observable matrices thus supply the information that a dispersion or Hamiltonian pseudospin alone cannot provide.

Our central result is a local index-transfer law [Sec. V, Eq. (22)] that relates the index of each approaching physical-spin vortex to the lower-band Berry charge, the sign of the field component of its inverse ray, and the geometry of the projected spin operators. At the simple touchings at Γ, K, and K′, symmetry pins equal-index zeros to both bands as their limiting states exchange branches. At each of the six off-center satellite touchings, the lower band gains one Chern unit as the field increases. Yet for the spin defined in Eq. (6), the law predicts that a vortex–antivortex pair with zero net spin index moves from the lower to the upper band. Direct microscopic tracking at a representative satellite confirms the predicted trajectories, indices, and band assignments.

Near the finite-momentum avoided crossing of the triangular-distortion and breathing modes, harmonic-selective spin cancellation produces a winding of +7 on a Γ-centered contour. Gapped valley slope reversals precede the corner inversion. At the zone-edge midpoint M, positive-norm modes dominate the field variation of the soft spin response. At the observed bifurcation, the positive-norm Jacobian alone remains nonsingular, and cancellation by the negative-norm sector is required for the full Jacobian to lose rank.

# II. Microscopic model and physical magnon spin

## A. Magnetic model and reference SkX

We consider a two-dimensional ferromagnetic skyrmion crystal (SkX) on a triangular atomic lattice with lattice constant $a$. The microscopic spin Hamiltonian contains nearest-neighbor ferromagnetic exchange, interfacial Dzyaloshinskii–Moriya interaction (DMI), and a perpendicular magnetic field [15,16]:

$$\mathcal{H}_{\mathrm{spin}} = -J \sum_{\langle i,j \rangle} \boldsymbol{S}_i \cdot \boldsymbol{S}_j - d \sum_{\langle i,j \rangle} \widehat{\boldsymbol{d}}_{ij} \cdot \left( \boldsymbol{S}_i \times \boldsymbol{S}_j \right) - g\mu_B B \sum_i S_i^z. \tag{1}$$

The spin operators are dimensionless, $J > 0$, and each nearest-neighbor bond is counted once. The DMI direction is $\widehat{\boldsymbol{d}}_{ij} = \widehat{\boldsymbol{\rho}}_{ij} \times \widehat{\boldsymbol{e}}_z$, where $\widehat{\boldsymbol{\rho}}_{ij}$ points from site $i$ to site $j$. We take $J = d = 1\ \mathrm{meV}$, $S = 1$, and $g\mu_B = 0.05788\ \mathrm{meV/T}$ ($g = 1$). The interval $8.2 \leq B \leq 16.4\ \mathrm{T}$ corresponds to reduced fields $g\mu_B B/(JS)$ of approximately 0.475–0.949. These parameters define a reference model rather than a material-specific parametrization.

We follow a family of Néel SkXs with one skyrmion per 81-site magnetic unit cell and magnetic period $9a$ [Fig. 1(a)]. The fixed skyrmion density isolates the field-induced contraction of individual skyrmions and the resulting changes in magnon eigenstates within a common magnetic Brillouin zone (BZ). Following the simulation-informed texture construction of Ref. [19] (using the atomistic simulation framework of Ref. [36]), we use a field-dependent initial skyrmion size. In contrast to the analytical reference texture in Ref. [20], the configuration used for spin waves here is obtained by independent classical relaxation at each field. The relaxation retains the site-centered, sixfold-symmetric reference. The classical energies lie below that of the field-polarized state at all 83 regularly sampled fields.

At 8.2 T the site-centered stationary configuration has two weak negative harmonic curvatures associated with discrete translational pinning, even after independent Newton relaxation. A triangle-centered stationary configuration is slightly lower in energy. We retain the site-centered family because its magnetic symmetry is particularly useful for resolving the reconstruction mechanisms. Selected higher-energy gaps and physical-spin expectations change little in the tested registry comparison, whereas the soft translational mode is appreciably more sensitive. The magnetic reference, classical relaxation, registry comparison and numerical stability checks are detailed in Sec. S1 of the Supplemental Material [35].

## B. Bosonic BdG formulation and harmonic stabilization

At each magnetic site we introduce a right-handed local frame $(\hat{\boldsymbol{e}}_{1i}, \hat{\boldsymbol{e}}_{2i}, \hat{\boldsymbol{e}}_{3i})$, with the third axis along the relaxed spin. The local-frame spin-wave expansion [37] to quadratic order in Holstein–Primakoff bosons, with an atomic-position Fourier convention, gives the Hermitian bosonic BdG matrix $\mathcal{H}(\boldsymbol{k}, B)$ in the Nambu basis $\left(\boldsymbol{a}_{\boldsymbol{k}}, \boldsymbol{a}_{-\boldsymbol{k}}^{\dagger}\right)^{T}$ (Sec. S2 A [35]). To define a common harmonic reference throughout the field interval, we use the momentum-independent correction

$$\mathcal{H}_{\mathrm{reg}}(\boldsymbol{k}, B) = \mathcal{H}(\boldsymbol{k}, B) + c(B) I_{2N}, \tag{2}$$

$$c(B) = \delta_M - \lambda_{\min}[\mathcal{H}(\varGamma, B)], \tag{3}$$

where $N = 81$ and the baseline target Hermitian margin is $\delta_M = 3 \times 10^{-4}\ \mathrm{meV}$. The correction respects the magnetic symmetry, acts only on the quadratic Hamiltonian, and fixes the minimum Hermitian eigenvalue at $\varGamma$. Among the 83 regularly sampled fields, the minimum eigenvalue of the unshifted Hermitian matrix at Γ is positive from 10.9 through 14.2 T and negative at every other sampled field. We check positivity away from Γ separately (Sec. S1 C of the Supplemental Material [35]). The correction is not a rigid shift of magnon energies. We retain the baseline prescription even when the unshifted Hermitian matrix is positive definite. Its magnitude and sign are determined by the unshifted curvature, not adjusted to obtain a particular band topology.

The physical magnon eigenstates satisfy the generalized Hermitian eigenproblem [38]

$$\mathcal{H}_{\mathrm{reg}} \varPhi_n = E_n \varSigma_3 \varPhi_n, \qquad \varSigma_3 = \begin{pmatrix} I_N & 0 \\ 0 & -I_N \end{pmatrix}, \tag{4}$$

$$\varPhi_n = \begin{pmatrix} \boldsymbol{u}_n \\ \boldsymbol{v}_n \end{pmatrix}, \qquad \varPhi_m^{\dagger} \varSigma_3 \varPhi_n = \delta_{mn}. \tag{5}$$

We order positive-energy, positive-norm modes by energy at each momentum, concentrating on the five lowest bands and using the sixth to check upper spectral isolation. We retain the full signed spectrum for microscopic response and effective-operator calculations. We test the sensitivity of the selected reconstructions to target margins of $10^{-4}$, $3 \times 10^{-4}$ and $10^{-3}$ meV, and, at 13 T, directly benchmark the higher-winding mechanism with $c = 0$ (Secs. V and VI).

## C. Physical spin and its momentum-space topology

At each field, the one-magnon state and the Bogoliubov vacuum are defined with respect to the same relaxed magnetic texture. Following Ref. [25], we define the physical spin of a harmonic magnon as the difference between the total spin expectations in these two states. The state $|n, \boldsymbol{k}\rangle = b_{n,\boldsymbol{k}}^{\dagger}|0\rangle$ adds one quasiparticle, and its physical spin in the laboratory frame is

$$\boldsymbol{s}_n(\boldsymbol{k}, B) = -\hbar \sum_{i=1}^{N} \hat{\boldsymbol{e}}_{3i}(B)\left(|u_{in}|^2 + |v_{in}|^2\right). \tag{6}$$

The linear transverse spin terms have zero expectation in both quasiparticle number states. The change of longitudinal boson occupation gives the sum of particle and hole intensities, in contrast to their difference in the canonical normalization (Sec. S2 B [35]). Equivalently, with $w_{ni} = |u_{in}|^2 + |v_{in}|^2$ and $p_{ni} = w_{ni}/\mathcal{N}_n$,

$$\mathcal{N}_n = \sum_i w_{ni} = 1 + 2\sum_i |v_{in}|^2, \qquad \mathcal{P}_n = -\sum_i p_{ni}\, \hat{\boldsymbol{e}}_{3i}, \tag{7}$$

$$\boldsymbol{s}_n = \hbar \mathcal{N}_n \mathcal{P}_n, \qquad |\mathcal{P}_n| \leq 1. \tag{8}$$

This factorization separates the enhancement due to anomalous bosonic mixing from the polarization of the noncollinear site contributions. A weak transverse expectation can arise from strong cancellation of substantial site contributions, and a physical-spin magnitude exceeding $\hbar$ is compatible with the bosonic normalization. The expectation need not represent a conserved or quantized spin. In Cartesian form, the same observable is represented by the independent Hermitian matrices

$$\mathcal{S}_\alpha = -\hbar \begin{pmatrix} \mathcal{E}_\alpha & 0 \\ 0 & \mathcal{E}_\alpha \end{pmatrix}, \qquad s_{n,\alpha} = \Phi_n^{\dagger} \mathcal{S}_\alpha \Phi_n, \tag{9}$$

where $\mathcal{E}_\alpha = \mathrm{diag}(\hat{e}_{3i,\alpha})$, for $\alpha = x, y, z$. No extra bosonic metric multiplies $\mathcal{S}_\alpha$ in this expectation. The operator is independent of momentum at fixed texture, although its projections onto magnon subspaces need not be. The longitudinal spin $s_{n,z}$ in Eq. (6) determines the explicit Zeeman contribution to the field derivative of the magnon energy. In noncollinear magnets, changes in the relaxed ordering directions with field can contribute substantially to this derivative [39]. This response contribution is absent from the fixed-axis spin expectation in Eq. (6). Mook et al. [40] used the negative field derivative to characterize the out-of-plane magnetic moment of magnons in a Néel SkX. In our calculation, the field dependence of the harmonic shift adds a separate term (Sec. S1 C [35]).

The transverse spin defines a gauge-invariant periodic complex field $z_n = (s_{n,x} + \mathrm{i}s_{n,y})/\hbar$. For an isolated band with a nonvanishing transverse field on a closed counterclockwise contour $\mathcal{C}$, its winding is

$$\nu_n(\mathcal{C}) = \frac{1}{2\pi} \oint_{\mathcal{C}} \mathrm{d}\,\mathrm{arg} z_n. \tag{10}$$

The winding number around a sufficiently small loop enclosing an isolated transverse-spin zero defines its local index. We call an isolated transverse-spin zero with nonzero winding a physical-spin vortex. A simple zero of index −1 is an antivortex. For a simple zero, this index is the sign of the Cartesian transverse-spin Jacobian determinant. Such a zero need not be a zero of the full spin or a band degeneracy. This observable topology is distinct from the eigenstate topology, characterized here by the Chern number $C_n$ of the positive-norm Bloch eigenline. We evaluate $C_n$ using oriented periodic bosonic-metric links [41], consistent with the bosonic Berry formalism [3,42], with the positive-$\mathrm{i}$ Berry-connection convention specified in Sec. S2 C [35]. At a spectral degeneracy, individual energy-ordered spin expectations are not uniquely determined by the energy alone. The projected spin operators on the degenerate subspace and their nondegenerate limits are required.

# III. Physical-spin textures and magnetic-field evolution

## A. Reference physical-spin textures and mode character

Figure 1(b) shows the reference spectrum at $B = 8.2\,\mathrm{T}$. The spin varies substantially in magnitude and orientation among the five lowest bands of this reference state. All five have negative longitudinal spin throughout the sampled magnetic Brillouin zone (see Figs. 1(c)–1(e) and the bottom row of Fig. S1 in Sec. S3 A of the Supplemental Material [35]). At Γ, for example, $s_{3,z}/\hbar = -0.306$ and $s_{4,z}/\hbar = -1.090$. The corresponding enhancement factors are 1.044 and 1.609, and the longitudinal polarizations are −0.293 and −0.677, respectively. Thus, the contrast reflects both anomalous occupation and different distributions of mode intensity over the noncollinear texture, rather than a difference in a quantized spin label.

The in-plane spin near Γ is predominantly tangential. For the magnetic point group $6m'm'$, sixfold rotations and magnetic mirrors imply a leading transverse field proportional to $i(k_x + ik_y)$ with a real coefficient. The radial component is identically zero on the Γ–K and Γ–M rays and first appears at fifth order in the expansion about Γ (Sec. S2 C [35]). The sign of the tangential spin is not determined by symmetry. Taking the counterclockwise tangent $\hat{\boldsymbol{e}}_z \times \hat{\boldsymbol{k}}$ as positive [Eq. (S29)], the five bands at 8.2 T have respective helicity signs $(+,-,+,+,-)$ on the resolved sampled populations, yet direct Γ-centered contour windings are +1 for all five. Opposite tangential directions need not imply opposite vortex indices. The full Cartesian maps and threshold-dependent directional statistics are given in Sec. S3 [35].

The spectrum can be interpreted in terms of distinct collective deformations of the reference skyrmion. We identify the modes from the linear coherent spin displacement, which is distinct from the one-magnon expectation in Eq. (6). At Γ, the active rotation eigenvalue of a mode is $\exp(-im\pi/3)$, where $m$ is an integer modulo six. The three modes central to our analysis are the triangular distortion (Tr, $m = 3$), the rotating dipolar excitation (A, $m = -1$), and the breathing excitation (B, $m = 0$), corresponding to bands 3, 4, and 5, respectively, at 8.2 T. Their normalized out-of-plane coherent oscillation patterns in Fig. 1(f) establish these identities.

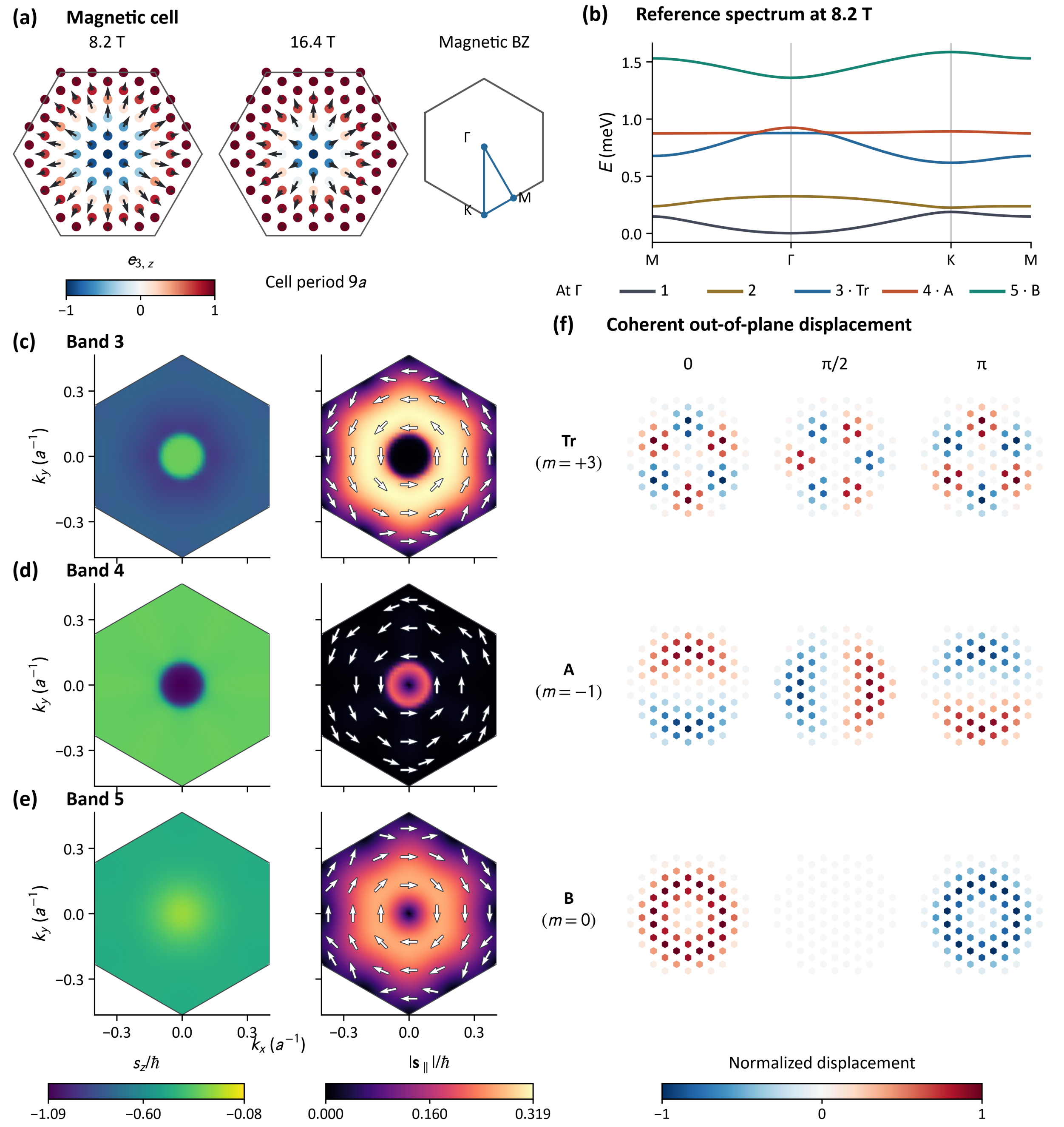

**FIG. 1. Physical spin of skyrmion-crystal magnons. (a) Relaxed site-centered magnetic unit cells at 8.2 and 16.4 T, with common equilibrium $e_{3,z}$ scale, in-plane spin arrows, and the magnetic Brillouin zone. (b) Five lowest magnon bands along M–Γ–K–M at 8.2 T, with Tr, A, and B identified at Γ. (c)–(e) Physical-spin maps of bands 3–5 at 8.2 T, showing $s_z/\hbar$ and the in-plane direction and magnitude of the physical spin on common scales. (f) Normalized coherent out-of-plane spin displacements for Tr, A, and B at phases 0, $\pi/2$, and $\pi$ of their respective oscillations. The phase convention and normalization are specified in Sec. S3 C [35]. The coherent patterns are not the one-magnon physical-spin expectations. Sparsely sampled, fixed-length arrows show directions above the 2% relative magnitude threshold and the applicable numerical floor, wherever the full arrow fits inside the magnetic Brillouin zone. Colors retain the absolute spin scale. The 8.2 T results use the frozen reference texture.**

The exact rotation eigenvalues, wall-harmonic coherences, and collective-coordinate overlaps are documented in Sec. S3 C [35]. The A and B labels follow the counterclockwise and breathing character discussed in the collective-mode literature [9–11,16], allowing for the opposite spin/magnetic-moment convention. The rotation labels characterize the discrete symmetry at Γ, not continuous angular momentum or global band identities.

## B. Spin reconstruction at an avoided crossing

At the reference field, the Tr and A branches approach one another at finite momentum. The 3–4 gap has a minimum of approximately 0.0104 meV on Γ–K and 0.00883 meV on Γ–M near $k = 0.10/a$ [Fig. 2(d)]. This avoided crossing is accompanied by a sharp redistribution of longitudinal spin. To distinguish it from an actual spin-sign reversal, we define the adjacent-band contrast

$$D_{n,n+1}(\boldsymbol{k}, B) = s_{n+1,z}(\boldsymbol{k}, B) - s_{n,z}(\boldsymbol{k}, B). \tag{11}$$

The contrast $D_{34}$ changes from negative at Γ to positive just outside the small-gap region, although both longitudinal components remain negative. Its zero is near $k = 0.103/a$ on both rays [Fig. 2(e)], close to but distinct from the gap minimum. The gap and contrast are thus independent diagnostics.

The evolution of the full microscopic internal profiles provides direct evidence for an exchange of mode character. We compare the atomic-position BdG eigenvectors with the same-field Γ references using normalized Euclidean and bosonic-metric similarities. At fixed texture, the Euclidean similarity equals the normalized overlap of their internal coherent amplitudes (Sec. S3 C [35]). On the outer side of the avoided crossing, the lower branch acquires a predominantly A-like profile and the upper branch a predominantly Tr-like profile [Fig. 2(f)]. For example, the squared off-diagonal profile similarities at $k = 0.19/a$ along Γ–M are approximately 0.81 and 0.76 in the independently reconstructed 8.2 T radial calculation. The energy-ordered eigenstates remain continuous through the resolved gap, so the microscopic character exchange and associated spin reconstruction do not require a spectral degeneracy at finite momentum.

As the field increases toward the first Γ inversion, the small-gap region contracts to a sampled radius of approximately $0.028/a$ at 9.4 T. Above the inversion, the A character is already on the lower branch at Γ and the pronounced finite-momentum exchange is absent on the tested central rays. This evolution provides a direct example of field-controlled redistribution of physical spin by mode hybridization. Section IV develops the microscopic mechanism, and Sec. S3 D of the Supplemental Material [35] summarizes the complementary Tr–B and A–B reconstructions.

## C. Magnetic-field evolution and spectral topology

The distinct rotational identities of Tr, A, and B allow three successive zone-center inversions as the skyrmions contract with increasing field [Fig. 2(a)]. The Tr energy rises, the B energy decreases, and the A energy rises more slowly than that of Tr. The Tr–A, Tr–B, and A–B crossings occur near 9.518, 12.380, and 15.190 T, respectively. The A mode retains a more negative Γ spin than the Tr or B modes at the representative fields, and its spin is reassigned to a different energy-ordered branch at each relevant inversion [Fig. 2(b)]. The longitudinal spin contrasts at the three inversions are approximately 0.742, 0.0415, and 0.569 in units of $\hbar$. The small Tr–B contrast is particularly notable given the larger spectral charge of that touching: the spin contrast does not measure the Chern transfer.

The band Chern numbers resolve six phases in the regularized magnetic reference [Fig. 2(c)]. Bands 1 and 2 have zero Chern number at the representative gapped fields. The sequence for bands 3–5 is $(3,-2,1)$, $(1,0,1)$, $(1,-3,4)$, $(0,-2,4)$, $(0,4,-2)$, and $(0,2,0)$. The first three inversions transfer two, three, and one Chern units, respectively, from the lower member of the crossing pair to its upper member. Their microscopic coupling windings are discussed in Sec. IV and Sec. S5 [35]. Above the A–B inversion, the Γ order remains B, A, Tr, but two further spectral transitions occur within the 4–5 pair. At approximately 15.892 T, six off-center satellite touchings (three per inequivalent valley) each transfer one Chern unit into band 4. At approximately 16.016 T, the two valley-center touchings each transfer one unit in the reverse direction. The intermediate phase spans about 0.124 T. The distinct touchings are verified by local gap refinement and oriented enclosing-surface Berry fluxes, not inferred merely from integer differences (Sec. S4 [35]). The sum of the three Chern numbers is +2 at the six representative fields, consistent with the internal transfers and the sampled exterior separation of the cluster.

For the same ratio of DMI to exchange, Díaz et al. [16] found a breathing–counterclockwise inversion at a reduced field $b_c = g\mu_B B_c/(JS) = 0.88$, close to the value of 0.879 for the A–B inversion in our reference. Including the triangular-distortion sector, our pair $(C_3, C_4 + C_5)$ changes from $(1,1)$ to $(0,2)$ across the A–B inversion. This reproduces the numerical Chern-number redistribution reported in Ref. [16] for their third and fourth bands across the corresponding inversion. In that study, the nearly flat bands carry zero Chern number. The comparison is at the combined-sector level, rather than a one-to-one eigenline identification. Beyond the reported topological decoupling of the nearly flat and dispersive bands in Ref. [16], our calculation resolves further internal transfers, including the two separate valley transitions. The present calculation builds on the triangular-lattice study of Ref. [20] by independently relaxing the magnetic texture at each field and using a smaller harmonic correction.

These results show why a spectral description alone is insufficient: mode hybridization can reconstruct physical spin even when the energy gap remains open, and the spin contrast at an inversion does not set its Berry charge. We now develop a microscopic description in which the effective Hamiltonian and the observable spin operators are treated together.

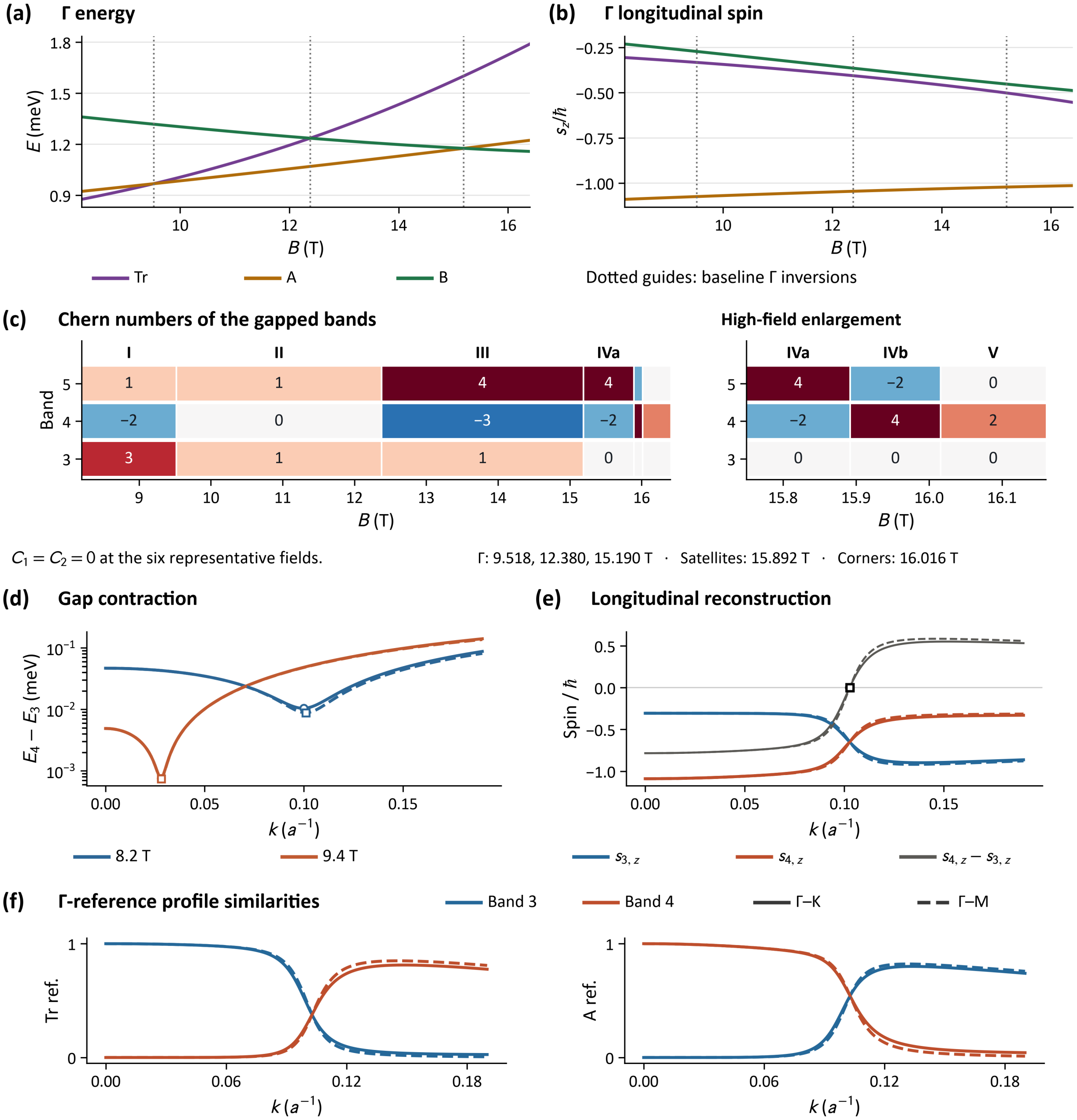

**FIG. 2. Magnetic-field-driven spectral and spin reconstruction. (a) Zone-center energies of the Tr, A, and B symmetry sectors from 83 independently relaxed regular-field samples, with the three Γ inversions marked. (b) Longitudinal physical spin of the same characteristic modes. The energy-band assignments change at the inversions. (c) Six Chern phases. Bands 1 and 2 have zero Chern numbers at the six representative gapped fields. The high-field inset distinguishes satellite and corner transitions. (d) Band-3/4 energy separation along Γ–K and Γ–M at 8.2 T and 9.4 T, illustrating the contraction of the small-gap region. (e) Longitudinal spin and contrast of bands 3 and 4 on the two 8.2 T rays. (f) Squared normalized overlaps with the Tr and A coherent profiles at Γ [Eq. (S41)] across the 8.2 T avoided crossing. In (d)–(f), solid and dashed lines denote Γ–K and Γ–M, respectively. Open markers identify sampled gap minima in (d) and interpolated contrast zeros in (e). Panels (a), (b), and (d)–(f) use the baseline relaxation. The 8.2 T radial data are independently reconstructed. The phase boundaries in (c) use the tighter refinement.**

# IV. Microscopic effective theory of physical-spin reconstruction

## A. Simultaneous reduction of the Hamiltonian and physical-spin operators

The avoided crossings and inversions of Sec. III show that physical spin cannot be assigned to a band solely from its dispersion or its zone-center character. We construct a local effective description in which the Hermitian BdG matrix and the physical-spin operators are reduced to the same microscopic positive-norm subspace. Let $\boldsymbol{p} = \boldsymbol{k} - \boldsymbol{k}_0$ denote the displacement from the center of a patch, and let $V(\boldsymbol{p}, B)$ have $N_{\mathrm{cl}}$ columns spanning an isolated cluster of positive-norm states. The cluster can contain internal degeneracies as long as it remains isolated from the exterior spectrum. We use $N_{\mathrm{cl}} = 3$ for bands 3–5 near Γ and $N_{\mathrm{cl}} = 2$ for bands 4–5 near each valley. A metric polar alignment with the same-field, symmetry-resolved center states makes the basis smooth locally, without imposing a smooth gauge on the individual energy eigenvectors (Sec. S5 A [35]).

$$V^\dagger \Sigma_3 V = I_{N_{\mathrm{cl}}}, \qquad H_{\mathrm{eff}} = V^\dagger \mathcal{H}_{\mathrm{reg}} V, \qquad S_\alpha = V^\dagger \mathcal{S}_\alpha V. \tag{12}$$

The projected Hamiltonian is an ordinary Hermitian matrix. Its normalized eigenvectors $\boldsymbol{c}_n$ give the microscopic state and its physical spin as

$$H_{\mathrm{eff}} \boldsymbol{c}_n = E_n \boldsymbol{c}_n, \qquad \Phi_n = V \boldsymbol{c}_n, \qquad s_{n,\alpha} = \boldsymbol{c}_n^\dagger S_\alpha \boldsymbol{c}_n. \tag{13}$$

No extra metric multiplies the spin matrix. This is an exact identity for the microscopic cluster. A polynomial approximation of either projected matrix is a separate step. The spin is not generally a weighted average of the center spin values: it contains coherences between the reference modes and momentum-dependent operator elements arising from the variation of the microscopic subspace. The same exterior-mode admixture that renormalizes the dispersion also changes the observable. In the perturbative construction, this admixture includes positive- and negative-norm modes with their signed metric weights (Sec. S5 B [35]). In the numerical calculations, the operators are extracted directly from the aligned basis. The coefficient-space Berry connection also acquires a term from the moving microscopic basis. Although this term can change the curvature density, the local flux integer on an enclosing surface is unchanged under a smooth isolated-subspace identification (Sec. S5 A).

At the patch center, let $n_R$ be the order of the proper rotation and $\theta = 2\pi/n_R$ its angle. In the symmetry-resolved center basis, the rotation is represented by $\mathcal{R} = \mathrm{diag}\left(e^{i\ell_\mu\theta}\right)$, where $\ell_\mu$ is the integer rotation label of basis state $\mu$, defined modulo $n_R$. Define $S_+ = S_x + \mathrm{i}S_y$. Then $H_{\mathrm{eff}}$ and $S_z$ transform as $\mathcal{R}H_{\mathrm{eff}}\mathcal{R}^\dagger$ and $\mathcal{R}S_z\mathcal{R}^\dagger$, while $S_+$ transforms as $e^{\mathrm{i}\theta}\mathcal{R}S_+\mathcal{R}^\dagger$. In an entry $(\mu, \nu)$, the allowed monomials $p_+^u p_-^v$, with $p_\pm = p_x \pm \mathrm{i}p_y$, satisfy $u - v = \ell_\mu - \ell_\nu + j_\alpha$ modulo $n_R$, where $j_\alpha = 0$ for the scalar matrices and 1 for $S_+$. This difference in covariance is essential: the leading Hamiltonian coupling and the leading spin coherence need not have the same momentum order.

At Γ, the active coherent-mode label of Sec. III A and the charge used in the matrix-element selection rule obey $\ell_\mu = -m_\mu \pmod 6$. We use upright mode subscripts to distinguish the breathing mode B from the field variable.

## B. Virtual-mode mediation at the Tr–B inversion

At Γ the symmetry order is (Tr, A, B) with rotation charges $(3,1,0)$ modulo six. In this order, writing $k_\pm = k_x \pm \mathrm{i}k_y$, the leading terms of the aligned Hamiltonian are

$$H_\Gamma = \begin{pmatrix} \varepsilon_{\mathrm{Tr}} & \lambda_{\mathrm{TrA}} k_+^2 & g_{\mathrm{TrB}} \\ \lambda_{\mathrm{TrA}}^* k_-^2 & \varepsilon_{\mathrm{A}} & \lambda_{\mathrm{AB}} k_+ \\ g_{\mathrm{TrB}}^* & \lambda_{\mathrm{AB}}^* k_- & \varepsilon_{\mathrm{B}} \end{pmatrix}, \tag{14}$$

$$\varepsilon_\mu = E_\mu(\Gamma, B) + \alpha_\mu k^2, \qquad g_{\mathrm{TrB}} = \lambda_+ k_+^3 + \lambda_- k_-^3. \tag{15}$$

The displayed terms are leading in each entry, not a uniform third-order expansion. Both cubic harmonics are allowed. A reduction to the crossing pair must account for the third mode even when it is spectrally separated. This is particularly important at the Tr–B inversion, where A lies about 0.166 meV below the pair. Eliminating A within the positive-norm three-mode space gives the leading pair vertex $g_P = \Lambda_+ k_+^3 + \Lambda_- k_-^3$, with

$$\Lambda_+ = \lambda_+ + \frac{\lambda_{\mathrm{TrA}} \lambda_{\mathrm{AB}}}{2} \left( \frac{1}{E_{\mathrm{Tr}} - E_{\mathrm{A}}} + \frac{1}{E_{\mathrm{B}} - E_{\mathrm{A}}} \right), \qquad \Lambda_- = \lambda_-. \tag{16}$$

At the crossing, the two denominators are equal. In the common transported basis, the magnitude of the mediated positive cubic term is 3.786 meV·$a^3$, 12.8 times the direct magnitude 0.2966 meV·$a^3$. Destructive interference leaves $|\Lambda_+| = 3.48945$ meV·$a^3$, in close agreement with 3.48920 meV·$a^3$ extracted from the independent aligned pair [Fig. 3(b)]. The negative harmonic has magnitude 0.8902 meV·$a^3$. In the direct three-mode vertex alone, the negative harmonic dominates, but the A-mediated pathway reverses that dominance. Consequently, the leading pair vertex has winding +3 rather than −3. For the pre-inversion basis order, positive signed mass slope and positive-i Berry convention, the lower-band Berry charge is minus this winding (Sec. S5 C [35]). This explains the −3 transfer of band 4. The pathway amplitudes refer to the specified aligned basis.

The Tr–B inversion near 12.38 T lies within the interval of sampled positive unshifted Γ curvature (Sec. S1 C). Sixfold rotation distinguishes the Tr and B sectors. With only threefold rotation, their charges coincide modulo three and mixing at Γ is no longer forbidden.

Remarkably, the same virtual admixture enhances the physical spin. The B-row, A-column element of $S_+(\Gamma)$ is a nonzero constant $\chi_{\mathrm{BA}}$. The A-row, B-column element has no constant term. To linear order, the B-connected reduced basis vector contains $\lambda_{\mathrm{AB}} k_+/(E_{\mathrm{B}} - E_{\mathrm{A}})$ times the A vector, so the reduced B diagonal transverse coefficient is

$$\tilde{t}_{\mathrm{B}} = t_{\mathrm{B}} + \frac{\chi_{\mathrm{BA}} \lambda_{\mathrm{AB}}}{E_{\mathrm{B}} - E_{\mathrm{A}}}. \tag{17}$$

Here $t_{\mathrm{B}}$ is the three-mode B diagonal coefficient of $k_+$. At the baseline second inversion, the direct and mediated terms are $-0.3629\mathrm{i}$ and $-6.391\mathrm{i}$ in units of $\hbar a$, respectively [Fig. 3(c)]. Both terms have negative imaginary parts, and the magnitude of the mediated term is 17.6 times that of the direct term. The reduced coefficient $-6.754\mathrm{i}$ agrees with the independently aligned pair value $-6.753\mathrm{i}$ to 0.022%. This enhancement arises from intermode physical-spin coherence and Hamiltonian mixing, not simply from the bosonic norm. The physical band response also includes Tr–B mixing.

The enhancement and the cubic coupling originate from the same A admixture [Fig. 3(a)], but their observable and spectral consequences are distinct. The microscopic three-mode model reproduces the local spin evolution at independently sampled momenta [Fig. 3(d)], and the higher radial terms in the pair Hamiltonian are needed to resolve the exceptionally narrow anisotropic gap at 12.4 T. We analyze the other Γ inversions and the two-valley interaction in Secs. S5 C and S5 D [35]. In particular, competing linear and quadratic valley vertices produce separate satellite and corner touchings, and the fitted momentum-dependent spin operators substantially improve physical-spin predictions over a constant-operator approximation. At 16.0 T, the largest absolute held-out Cartesian error over the two valleys is about $4 \times 10^{-6}\hbar$ for the eighth-order full model, compared with $0.081\hbar$ for the same Hamiltonian and constant spin operators (Sec. S5 E).

The cubic Tr–B inversion illustrates how virtual mixing with a third mode modifies both the Hamiltonian and the spin operators. We now turn to simple touchings and use the joint projection to predict the index of each approaching spin vortex and the band that carries it on either side.

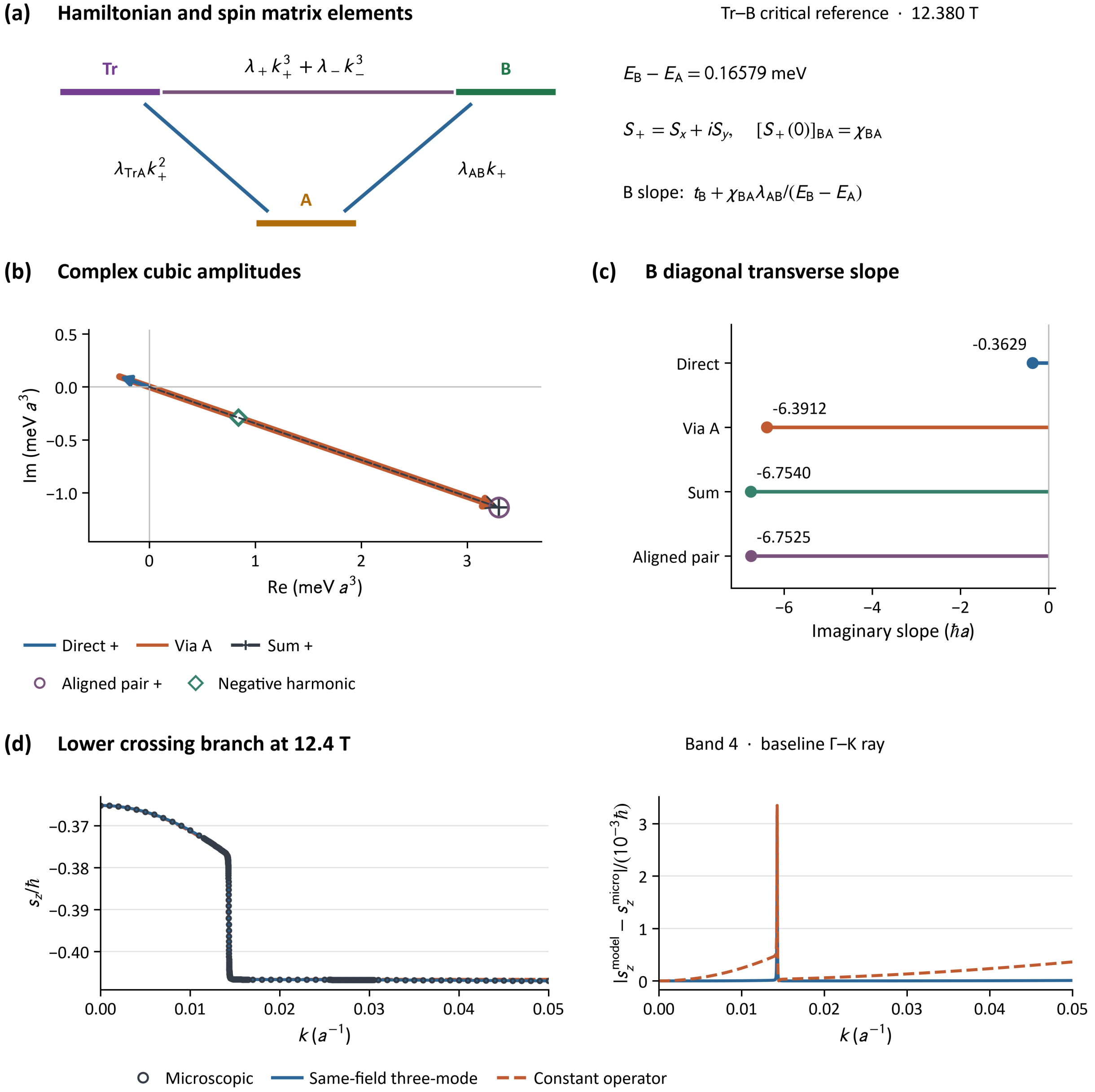

**FIG. 3. Microscopic mediation of Hamiltonian and physical-spin couplings at the Tr–B inversion. (a) Leading direct Tr–B and A-mediated pathways in the transported three-mode basis, including the constant B–A transverse-spin matrix element. (b) Complex direct, mediated and combined positive cubic coefficients, negative harmonic and independently aligned pair coefficient at the baseline critical field. All use the same phase convention. (c) Imaginary parts of the direct, mediated, combined and independently extracted B diagonal transverse slopes. (d) On the local Γ–K ray at 12.4 T, the left subpanel shows the longitudinal physical spin of band 4 from the microscopic calculation, the same-field three-mode model, and the constant-operator approximation. The right subpanel shows the absolute model-minus-microscopic longitudinal-spin errors. The coefficients in (b) and (c) are matrix elements, not individual band spin slopes at degeneracy.**

# V. Local theory and microscopic realization of interband spin-vortex exchange

## A. General local index-transfer relation

The local topology of the transverse physical spin depends on two distinct structures: the Hamiltonian that selects the energy eigenstates and the spin operators that determine their observable polarization. For an isolated positive-norm pair, Eq. (12) provides a smooth two-dimensional basis through an internal degeneracy. In this basis, write

$$H_{\mathrm{eff}} = d_0 I + \boldsymbol{d} \cdot \boldsymbol{\sigma}, \qquad S_\alpha = t_\alpha I + \boldsymbol{L}_\alpha \cdot \boldsymbol{\sigma}, \qquad \boldsymbol{s}_\pm = \boldsymbol{t} \pm L\hat{\boldsymbol{d}}. \tag{18}$$

Here $\boldsymbol{\sigma}$ denotes the Pauli matrices, $\hat{\boldsymbol{d}} = \boldsymbol{d}/|\boldsymbol{d}|$, $L$ has rows $\boldsymbol{L}_\alpha^T$, and the signs label the upper and lower energy branches. More generally, the spin expectation of a normalized pair state with unit pseudospin $\boldsymbol{n}$ is $\boldsymbol{t} + L\boldsymbol{n}$. The pseudospin sphere is a sphere of coefficient states, not of physical-spin directions. The trace part $\boldsymbol{t}$ is essential: unlike an ideal Pauli spin, the two physical-spin vectors are not generally opposite.

Consider a touching at $(\boldsymbol{k}_c, B_c)$, and evaluate the spin matrices there in the smooth pair basis. The transverse-zero condition is $T\boldsymbol{n} = -\boldsymbol{t}_\parallel$, where $T$ consists of the $x, y$ rows of $L$ and $\boldsymbol{t}_\parallel = (t_x, t_y)^T$. For rank two, define the oriented null vector $\boldsymbol{\ell} = \boldsymbol{L}_x \times \boldsymbol{L}_y$ and the minimum-norm solution $\boldsymbol{n}_0 = -T^T(TT^T)^{-1}\boldsymbol{t}_\parallel$. If $|\boldsymbol{n}_0| < 1$, the constraint line intersects the sphere transversely at two directions [Fig. 4(a)]:

$$\boldsymbol{n}_{1,2} = \boldsymbol{n}_0 \pm \sqrt{1 - |\boldsymbol{n}_0|^2}\, \frac{\boldsymbol{\ell}}{|\boldsymbol{\ell}|}. \tag{19}$$

The directions are limiting states of approaching transverse zeros. For a simple touching, introduce $\boldsymbol{\xi} = (\delta k_x, \delta k_y, \delta B)^T$, with $\delta\boldsymbol{k} = \boldsymbol{k} - \boldsymbol{k}_c$ and $\delta B = B - B_c$. The linearization and lower-band Berry charge in our convention are

$$\boldsymbol{d} = \mathsf{J}_{\mathrm{H}}\boldsymbol{\xi} + O(|\boldsymbol{\xi}|^2), \qquad \mathsf{J}_{\mathrm{H}} = (\mathsf{J}_{\mathrm{H},x}, \mathsf{J}_{\mathrm{H},y}, \mathsf{J}_{\mathrm{H},B}), \qquad Q_- = \mathrm{sgn}\mathrm{det}\mathsf{J}_{\mathrm{H}}, \tag{20}$$

where $\mathrm{det}\mathsf{J}_{\mathrm{H}} \neq 0$, and the remainder uses a fixed local coordinate scaling. The lower-band Berry charge $Q_-$ is the outward Berry flux through a small enclosing surface in $(k_x, k_y, B)$ space divided by $2\pi$. As the field increases, each touching contributes $Q_-$ to the change in the lower-band Chern number (Sec. S4 A [35]). A zero with limiting pseudospin $\boldsymbol{n}_j$ requires $\boldsymbol{d} = \varrho\boldsymbol{n}_j$ in the linearized theory, where $\varrho$ is signed because the two branches have pseudospins $\pm\hat{\boldsymbol{d}}$. Inverting Eq. (20) gives $\boldsymbol{\xi} = \varrho\boldsymbol{w}_j$, where $\boldsymbol{w}_j = \mathsf{J}_{\mathrm{H}}{}^{-1}\boldsymbol{n}_j$ defines the direction of the inverse-Hamiltonian ray. Resolving the field and momentum components gives

$$\varrho = \frac{\delta B}{w_{j,B}}, \qquad \delta\boldsymbol{k} = \delta B\, \frac{\boldsymbol{w}_{j,\parallel}}{w_{j,B}} + O(\delta B^2). \tag{21}$$

Here $\boldsymbol{w}_{j,\parallel}$ is the momentum part of $\boldsymbol{w}_j$, and $w_{j,B} \neq 0$. The upper branch is selected when $\varrho > 0$, the lower when $\varrho < 0$. The linear result extends to a smooth microscopic pair for sufficiently small nonzero detuning. At either side, differentiation of the normalized Hamiltonian direction projects onto the tangent plane of the pseudospin sphere. The resulting Cartesian spin Jacobian has a determinant proportional to $(\boldsymbol{\ell} \cdot \boldsymbol{n}_j) w_{j,B} \mathrm{det} \mathsf{J}_{\mathrm{H}} / \varrho^2$. Consequently, the index of the approaching spin zero is

$$q_j = Q_- \, \mathrm{sgn}(w_{j,B}) \, \mathrm{sgn}(\boldsymbol{\ell} \cdot \boldsymbol{n}_j). \tag{22}$$

The signs are invariant under a smooth unitary change of pair basis, and the index on a given ray is the same on the two sides of the touching. Equations (19)–(22) constitute a conditional local index-transfer relation. Its hypotheses are a smooth isolated positive-norm pair, nonsingular $\mathsf{J}_{\mathrm{H}}$, rank-two transverse constraints, two transverse sphere intersections and nonzero field components of both inverse rays. The determinant derivation and the extension to momentum- and field-dependent spin operators are given in Sec. S6 [35]. The physical-spin index is not fixed by the Berry charge alone.

## B. Two generic exchange classes

The two sphere intersections have opposite signs of $\boldsymbol{\ell} \cdot \boldsymbol{n}_j$. Their inverse-ray field components distinguish two generic possibilities [Figs. 4(b) and 4(c)].

**Class I — reciprocal exchange.** If $w_{1,B}$ and $w_{2,B}$ have opposite signs, Eq. (22) gives equal spin indices. There is one approaching zero on each energy branch on either side of the touching. The limiting pseudospin directions exchange branches when the detuning changes sign. The zeros may be coincident in momentum on the two different bands, as at a symmetry center. The equal index is not necessarily positive in a general pair.

**Class II — neutral-pair transfer.** If the field components have the same sign, the two indices are opposite. Both zeros belong to one branch below the touching and to the other above it. Positive field components give lower-to-upper transfer as the field increases, and negative components give the reverse. Thus a nonzero Berry charge may accompany the transfer of a pair with zero net spin index. The two branch assignments concern zeros of the transverse expectation, not zeros of the full physical spin.

If both projected transverse-spin operators are traceless at the touching, the two limiting pseudospins are antipodal [Eq. (19)]. Their inverse rays then have opposite field components, so only Class I is possible under the hypotheses of Sec. V A. A nonzero transverse trace vector $\boldsymbol{t}_{\parallel}$ is therefore necessary, although not sufficient, for Class II transfer.

This classification is local to the approaching directions. If $|\boldsymbol{n}_0| > 1$, the frozen line misses the sphere, and no transverse-zero direction approaches the touching in this rank-two geometry. A tangent intersection, a rank-deficient transverse matrix, a ray with zero field component, or a singular Hamiltonian Jacobian requires a separate analysis. In particular, the quadratic Tr–A and cubic Tr–B inversions do not satisfy Eq. (20). Nor does the rule constrain unrelated zeros in the neighborhood or imply a global equality of spin indices and Chern numbers. The two classes demonstrate how the observable spin geometry qualifies the spectral information. The derivation applies equally to smooth Hermitian two-level reductions in other settings, with two Hermitian observable components satisfying the same rank, intersection, and inverse-ray conditions. For the bosonic problem, positive-norm projection provides such a reduction.

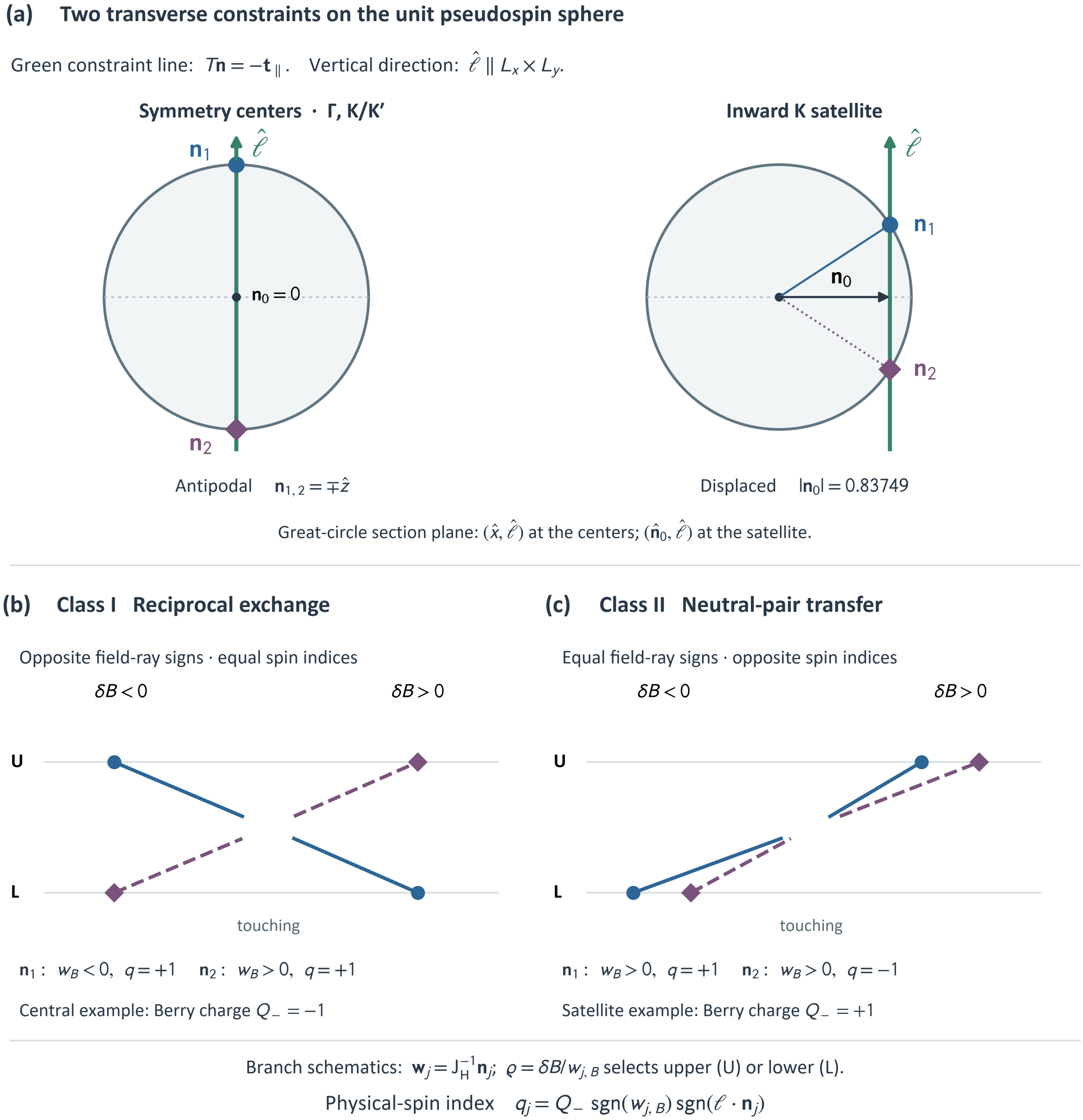

**FIG. 4. General geometry of spin-vortex exchange at a simple touching. (a) Great-circle sections of the unit coefficient-space pseudospin sphere and the rank-two transverse constraints, illustrated by the antipodal central and displaced inward-K-satellite intersections. The oriented null vector and the two limiting directions are identified. (b), (c) Schematic inverse-Hamiltonian ray and energy-branch diagrams for Class I and Class II, respectively. These diagrams do not show numerical energy dispersions. The field component determines the branch at each detuning, and the two signs in Eq. (22) determine the indices. The representative central and satellite examples have $Q_- = -1$ and +1, respectively. The diagrams describe limiting directions and local asymptotes. No individual-band expectation is assigned at the touching.**

## C. Microscopic realization

We apply the construction to the simple A–B inversion at Γ, the K/K′ center inversions, and the six off-center satellites of Sec. III C. At Γ and K, the leading upper-right pair coupling is $f = \lambda p_+$, with signed mass $M = \mu\delta B$ in the pre-inversion representation order. The constant transverse matrix has only its lower-left element $\chi$ nonzero. Its transverse trace vanishes, so the limiting directions are the two pseudospin poles, and the inverse rays have opposite field components $\mp 1/\mu$. Since $\mu > 0$, $Q_- = -1$, and both spin indices are +1. The zeros remain at the symmetry centers on both bands, but the A/B and valley-rotation identities exchange energy branches [Fig. 5(a)]. This is Class I: it does not amount to moving one unit of physical-spin index from the lower to the upper band.

At threefold and sixfold symmetry centers, rotational covariance itself pins the transverse zeros and fixes their simple indices to +1 (Sec. S6 A). The central Class I examples therefore serve as a symmetry consistency test of the index law and describe the exchange of the limiting coefficient states. A generic off-center Class I touching was not identified in the investigated model.

Direct microscopic tests at detunings ±0.1 and ±0.5 mT verify the +1 windings on both branches at Γ and both valleys, at two contour radii and two angular resolutions, for independently tightened textures. All 48 paired decisions pass the spin-amplitude and spectral-resolution tests (Sec. S6 C [35]). The leading singular contribution to the detuned transverse slope has magnitude $|\chi\lambda|/(2|\mu\delta B|)$. The regular operator terms modify its finite-detuning magnitude, particularly at K, without changing the verified index.

The off-center event provides a qualitatively different realization. The inward K satellite lies at $\boldsymbol{k}_c = \boldsymbol{K} + (0,0.05225)/a$ near 15.892 T. The affine line is displaced, with $|\boldsymbol{n}_0| = 0.8375$, and the two inverse rays have positive field components, approximately 143.0 and 1.80 T/meV. Their momentum slopes along the laboratory inward ray are −0.2122 and +1.665 in units of $a^{-1}/\mathrm{T}$, and their spin indices are +1 and −1, respectively. Here $Q_- = +1$. Since both inverse rays have positive field components, Eq. (21) places both zeros on band 4 below the touching and on band 5 above it. The other five satellites follow the proper-rotation relation [Fig. 5(b)]. The charges are separately verified by microscopic surface fluxes.

The direct spin-zero trajectories confirm this Class II prediction [Fig. 5(c)]. At eight detunings from −0.8 to +0.8 mT, both refined roots are found on the predicted branch with the predicted indices. At the two smallest detunings, ±0.01 mT, the maximum absolute displacement error of the linear prediction is $2.85 \times 10^{-9}/a$. At ±0.8 mT it grows to $1.72 \times 10^{-5}/a$. The two indices sum to zero although band 4 gains one Chern unit per satellite.

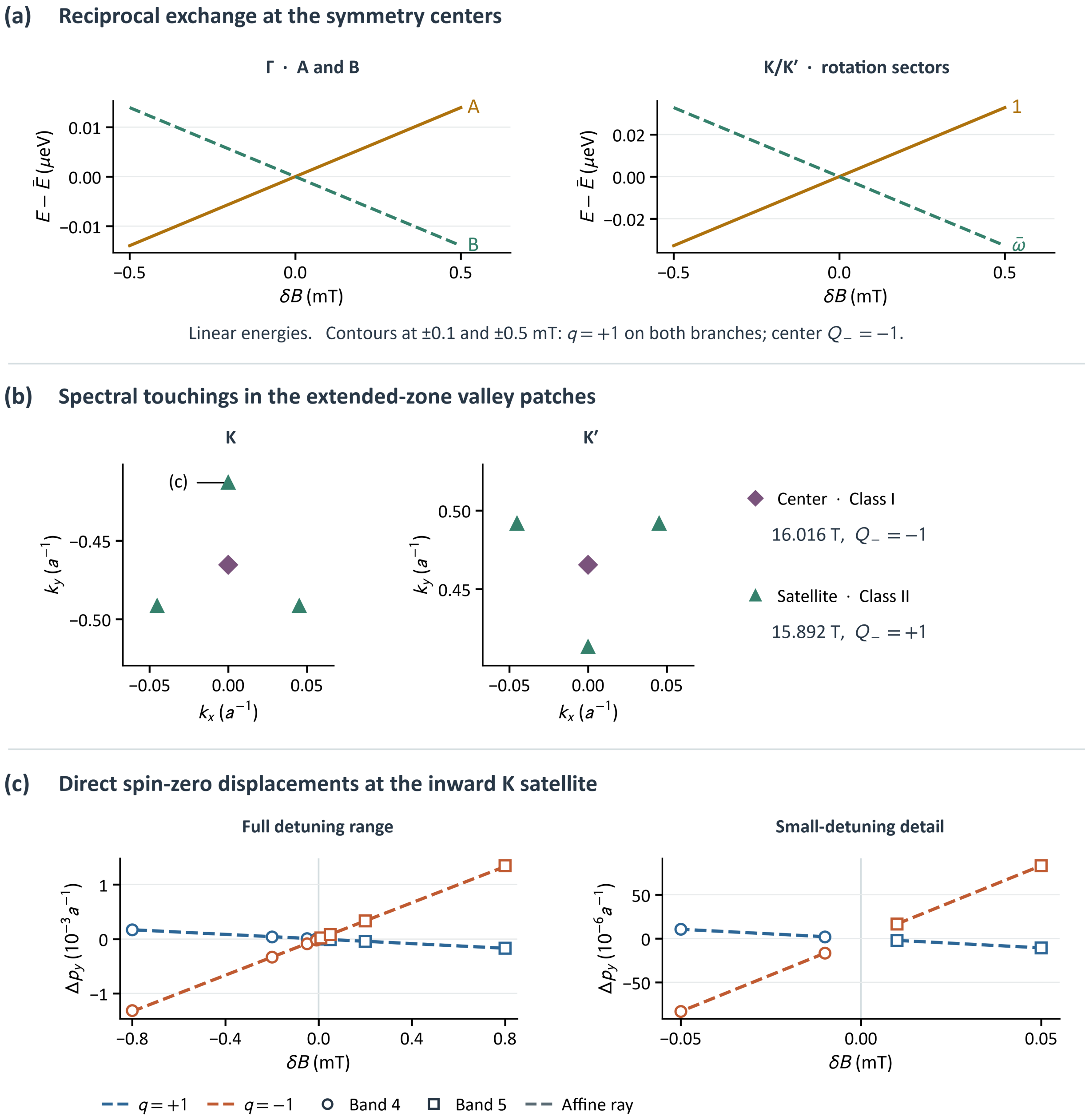

**FIG. 5. Microscopic realization of the two exchange classes. (a) Leading linear center representation energies relative to their pair mean at the A–B Γ inversion and K/K′ inversion, with the equal +1 central spin indices verified on detuned contours. At $\mathbf{K}$ and $\mathbf{K}'$, $\mathbf{1}$ and $\bar{\boldsymbol{\omega}} = \boldsymbol{e}^{-2\pi i/3}$ are the threefold rotation eigenvalues of the two states in the crossing pair (Sec. S5 A [35]). (b) Locations of the six satellite and two corner spectral touchings in the two extended-zone valley patches, identifying the two exchange classes and lower-band Berry charges. Reciprocal images are not additional events. (c) Direct displacements of the two transverse-spin zeros at the representative inward K satellite compared with the linear inverse-ray predictions. Marker shapes identify bands 4 and 5 and colors distinguish the local indices. The displacement is relative to the corresponding spectral touching, not K.**

We tested the robustness of this transfer by independently relocating the inward satellite at the alternative harmonic margins $\delta_M = 10^{-4}$ and $10^{-3}$ meV. At each margin the pair remains separated from its exterior modes, the affine intersections and positive field-ray signs persist, and both the direct Jacobians and local contours give the same two opposite indices and branch transfer. The outward Berry flux again gives $(Q_-, Q_+) = (+1, -1)$. Across the 96 paired contour decisions at these two margins, including enclosing contours on both branches, the minimum sampled spin-to-floor ratio exceeds $2.58 \times 10^3$ and the minimum adjacent-gap-to-resolution ratio exceeds $1.48 \times 10^6$ (Sec. S6 D [35]).

The same local theory therefore explains two different forms of interband reconstruction, and shows why even the sign or magnitude of a spectral charge is insufficient to determine the associated physical-spin evolution. We next consider changes in the spin-zero pattern for which no spectral touching occurs.

# VI. Physical-spin topology within spectrally isolated bands

## A. Higher windings and microscopic spin cancellation

The interband reconstruction of Sec. V requires a spectral touching. A second family of mechanisms occurs in momentum–field neighborhoods where the band remains separated from its neighbors, allowing the transverse-spin field to reorganize without a local spectral touching. On a circle about Γ, sixfold covariance restricts the angular harmonics of $s_{n,+} = s_{n,x} + i s_{n,y} = \hbar z_n$ to $m = 1 + 6l$, with $l \in \mathbb{Z}$. Retaining $m = 1,7,-5$ and defining $w = e^{6i\theta}$ gives

$$s_{n,+}^{(3)} = e^{i\theta} \frac{P(w)}{w}, \qquad P(w) = c_7 w^2 + c_1 w + c_{-5}. \tag{23}$$

The $c_m$ are Fourier coefficients of the dimensionful physical spin at the chosen radius and field, not small-momentum Taylor coefficients. As $\theta$ increases by $2\pi$, $w$ traverses the unit circle six times. The prefactor $e^{i\theta}$ contributes one turn, and the argument principle applied to $P(w)/w$ gives $\nu^{(3)} = 1 + 6(N_{\text{in}} - 1)$, where $N_{\text{in}}$ counts polynomial roots strictly inside the unit circle, with multiplicity. When the truncated field is nonzero on the contour, the quadratic polynomial permits windings of −5, +1 and +7. The auxiliary roots are not physical momentum-space zeros. The complex coefficients, including their relative phases, determine the winding. This geometry is analogous to momentum-space radiation-polarization vortices and higher charges in photonic bound states in the continuum [30–32]. Here the field is the microscopic one-magnon physical-spin expectation of Eq. (6), and its zeros need not be radiatively dark or have any particular spectral charge.

At 13 T, band 4 has winding +1 at $k = 0.080/a$ and +7 at $0.150/a$. The directly refined sixfold orbit of simple +1 zeros at $0.1052/a$ accounts for this difference [Figs. 6(a) and 6(b)]. At 15.7 T, band 4 also has winding +7 on the $0.395/a$ circle. The three-harmonic model gives +1, whereas eleven harmonics reproduce +7 with a positive sampled approximation margin. Band 5 at 16.4 T has winding −5 on the $0.320/a$ circle, with six −1 zeros between the inner and outer contours. All three orbits have resolved adjacent energy gaps at the roots and on the tested annular boundaries (Sec. S7 A [35]). A winding of seven thus does not imply a single zero of index seven.

The microscopic origin of the enhanced winding is revealed by decomposing each angular coefficient into the Fourier amplitudes $b_{i,m}$ of the site terms of Eq. (6). Define

$$c_m = \sum_i b_{i,m}\,, \qquad R_m^{\mathrm{site}} = \frac{|c_m|}{\sum_i |b_{i,m}|}. \tag{24}$$

This ratio differs from the instantaneous net-to-gross spin ratio. At 13 T on the inner $0.080/a$ circle, the conventional $m = 1$ harmonic has magnitude 0.3067 $\hbar$ and retains 98.25% of its gross site amplitude. On the outer $0.150/a$ circle only 0.364% of the gross conventional harmonic survives, whereas the seventh harmonic retains 96.68% [Fig. 6(c)]. The aligned mode weights also change from predominantly B and A to 99.60% Tr. In that basis, the signed diagonal and coherence contributions to $c_1$ on the outer circle are +0.0009210i and −0.0007810i $\hbar$. Their destructive interference is a complementary, basis-dependent diagnostic, whereas the site cancellation is gauge invariant. At 16.4 T the weak Tr-like band instead retains a substantial fraction of the −5 harmonic. The mixed 15.7 T case does not exhibit the same extreme site cancellation. Thus neither the Γ representation nor a small bandwidth or Chern number determines the observable winding.

This higher-winding orbit connects directly to the microscopic reconstruction of Sec. IV B. At 13 T the Γ–K band-4/5 gap minimum is at $0.09186/a$, and the sixfold orbit lies just outside it, at $0.1052/a$. On the inner circle, band 4 has weights of about 69.4% B and 30.0% A in the aligned three-mode basis, whereas the outer circle is 99.6% Tr-like (Table S34). At the earlier Tr–B inversion, the strongly mediated B coefficient is about $-6.75i\hbar a$, compared with the small Tr diagonal coefficient $0.00748i\hbar a$. Although these near-center coefficients are not the 13 T finite-radius Fourier amplitudes, their contrast helps explain the change from a strong conventional response to the weak Tr-like exterior where higher harmonics dominate.

The 13 T mechanism survives complete removal of the actual harmonic shift on the same relaxed textures. The unshifted Γ Hermitian minimum is positive (approximately $1.397 \times 10^{-4}$ meV), and the six raw roots have mean radius $0.10526/a$, a shift of only 0.0185%, and retain index +1. The two adjacent gaps at these roots are approximately 0.313 and 0.0179 meV. Both fixed and recentered annuli retain the +1 to +7 winding difference, and the outer conventional and seventh harmonic survival fractions are 0.3638% and 96.69% [Fig. 6(d)]. The unshifted matrix is positive on the 1,925-point zone mesh at 13 T (Table S3), and the direct zero-shift benchmark is detailed in Sec. S7 B.

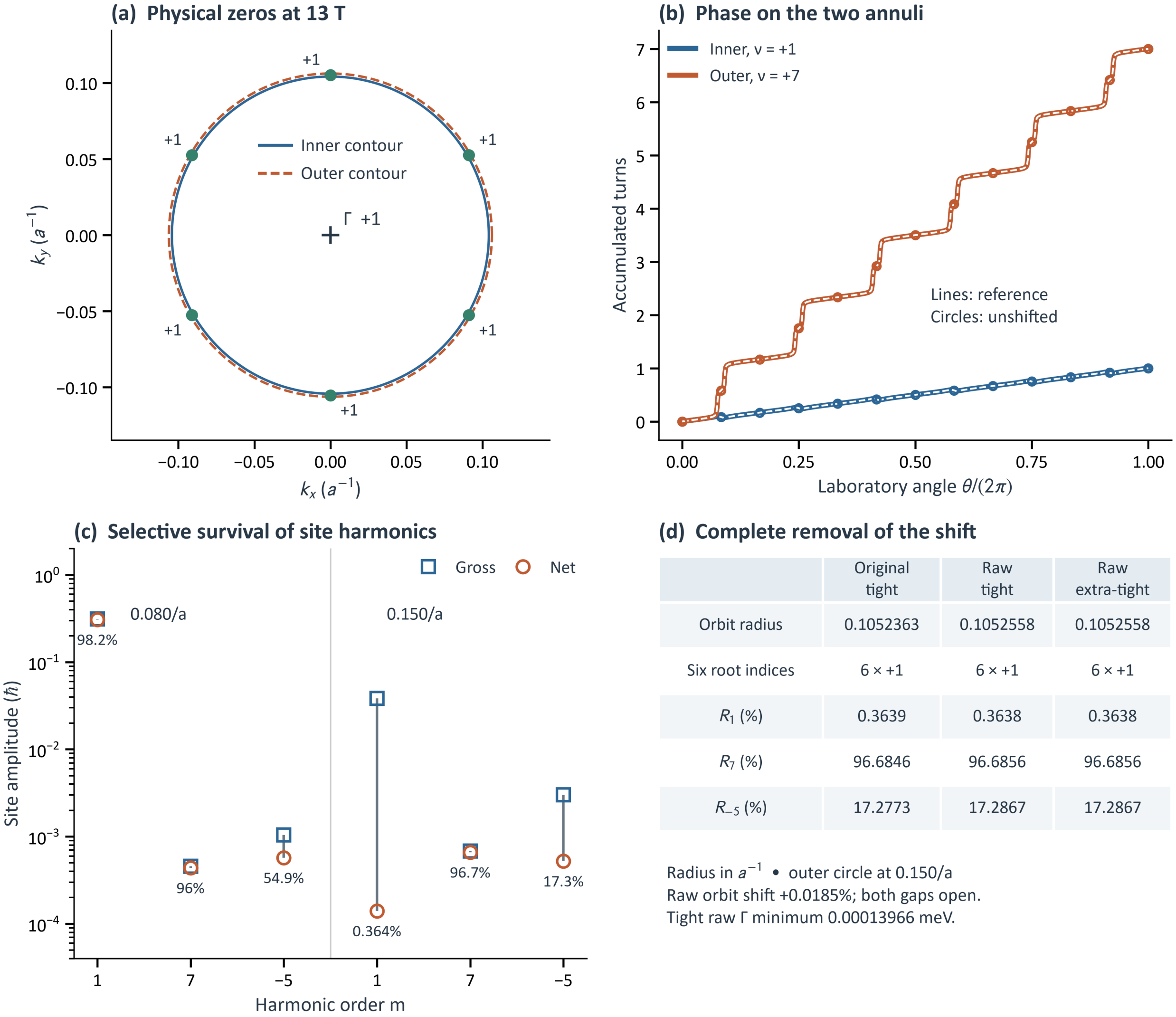

**(d) Complete removal of the shift**

| | Original tight | Raw tight | Raw extra-tight |
|---|---|---|---|
| Orbit radius | 0.1052363 | 0.1052558 | 0.1052558 |
| Six root indices | 6 × +1 | 6 × +1 | 6 × +1 |
| $R_1$ (%) | 0.3639 | 0.3638 | 0.3638 |
| $R_7$ (%) | 96.6846 | 96.6856 | 96.6856 |
| $R_{-5}$ (%) | 17.2773 | 17.2867 | 17.2867 |

Radius in $a^{-1}$ • outer circle at 0.150/a
Raw orbit shift +0.0185%; both gaps open.
Tight raw Γ minimum 0.00013966 meV.

**FIG. 6. Higher finite-contour winding through microscopic spin cancellation. (a) The six off-center band-4 spin zeros at 13 T lie between two Γ-centered contours of radii 0.1042363/a (solid blue) and 0.1062363/a (dashed orange). The labels give the local indices of the zeros. (b) Direct accumulated phases at the adaptive annular radii on either side of the orbit, comparing regularized and unshifted results at the same nominal reference-centered radii and identical angular nodes. The physical winding increases by six. (c) Gross site-harmonic magnitudes and surviving fractions for m = 1, 7 and −5 on the inner 0.080/a and outer 0.150/a circles, showing selective conventional-harmonic cancellation. (d) Unshifted benchmark on the same tight and extra-tight textures: refined root radius and local indices, and outer harmonic survival fractions compared with the original stabilization policy.**

## B. Field-driven spin-zero bifurcations

A change of winding on a fixed contour can result from passage of a pre-existing zero through its boundary. More fundamentally, the field can change the number or indices of zeros within an isolated band. Near K, let $\boldsymbol{p} = \boldsymbol{k} - \boldsymbol{K}$ and let $j = 1,2$ label the branches connected at the center to rotation sectors $1$ and $\overline{\omega}$, respectively [Fig. 5(a)]. Before the corner inversion, these correspond to bands 4 and 5, respectively. Threefold symmetry allows

$$s_{j,+} = A_j(B)p_+ + D_j(B)p_-^2 + O(p^3). \tag{25}$$

At $\mathrm{K}$, the energy of sector $1$ minus that of sector $\overline{\omega}$ equals $2M_0$, where $M_0$ is the signed center mass. The magnetic mirror makes $A_j$ imaginary and $D_j$ real. At nonzero center mass, the diagonal and coherence terms in the projected spin operator can cancel in $A_j$ while the quadratic coefficient remains nonzero. As the imaginary part of the linear coefficient $A_j$ changes sign, the central zero retains index +1 on either side of the reversal. Together with three −1 zeros at leading radius $|A_j/D_j|$, it carries a total index of −2. At $A_j = 0$ the four zeros coalesce into a quadratic zero of index −2, and the triplet subsequently re-emerges rotated by 60°. At the numerical critical fields, the finite contours yield winding −2. A residual nonzero $A_j$ would leave an inner region of winding +1 below the resolution of these contours. This mechanism is observed in bands 4 and 5 near 15.81537 and 16.01014 T, with center gaps of 0.02609 and 0.000778 meV, respectively.

The two valley reversals are gapped precursors of the subsequent corner inversion in this model: Eq. (S97) separates the regular diagonal slope from the coherence term $\pm\chi\lambda/(2M_0)$, whose magnitude grows as $|M_0|$ decreases. Their competition cancels the linear coefficient at the two observed reversals (Table S37). The cancellation requires the appropriate relative signs and magnitudes. Proximity to a touching therefore does not guarantee a spin-slope reversal.

A separate off-center band-5 fold at 16.01021 T locally annihilates a +1 and −1 pair. Its square-root separation law and the distinct center-reversal mechanism follow from the full projected spin matrices (Sec. S7 C [35]). The band-5 slope reversal at $\mathrm{K}$ and the off-center fold are separated by approximately 73.34 µT in the tight reference. The magnon gap remains open at both events.

At the three inequivalent M points of the site-centered reference, twofold symmetry instead enforces odd transverse spin under $\boldsymbol{p} \mapsto -\boldsymbol{p}$ for $\boldsymbol{p} = \boldsymbol{k} - \boldsymbol{M}$. A central zero persists, but its simple index can have either sign. At the bifurcation, the transverse-spin Jacobian has rank one. Let $x$ measure displacement along its right null direction, the soft direction along which the transverse spin is unchanged to first order. Eliminating the regular coordinate by the implicit function theorem gives, for field detuning $\delta B$ from the spin event, the reduced scalar equation

$$g_M(x, \delta B) = a_M \delta B\, x + b_M x^3 + O(\delta B^2 x, \delta B x^3, x^5). \tag{26}$$

For nonzero $a_M, b_M$ the two symmetry-related partner zeros exist on the side $-a_M \delta B/b_M > 0$, with $x_\pm^2 \simeq -a_M \delta B/b_M$. Their derivative signs are opposite to that of the center. In the microscopic band-5 event near 15.957473 T, the center changes from −1 to +1, and two −1 partners emerge above it, retaining a total local index of −1 [Fig. 7(a)]. The direct roots at +0.1, +0.3 and +1 mT approach the cubic prediction as detuning decreases [Fig. 7(b)]. At the critical reference, the neighboring gaps are 0.09307 and 0.3100 meV, and the longitudinal spin is −0.5524 $\hbar$. The bifurcation is therefore not a degeneracy of magnon energies. Larger fixed enclosing ellipses retain winding −1. The critical inner-contour resolution is discussed in Sec. S7 E.

The twofold symmetry of the site-centered reference protects the odd normal form and central-index reversal. Breaking that symmetry allows even terms, including a constant offset in the reduced equation. A sufficiently small perturbation generically unfolds the pitchfork into a fold and a displaced surviving zero. The off-center band-5 fold is an example of a generic local spin-zero bifurcation, not a verified unfolding of the M event.

## C. Microscopic signed bosonic response

To resolve the microscopic contributions to the loss of rank of the observable Jacobian, we use the full signed bosonic eigensystem. For an isolated positive-norm state, differentiating the generalized eigenproblem and using signed completeness gives the physical-spin derivative at fixed texture,

$$\partial_{k_a} s_{n,\alpha} = 2\mathrm{Re} \sum_{m \neq n} \frac{\sigma_m \left(\Phi_n^\dagger \mathcal{S}_\alpha \Phi_m\right)\left(\Phi_m^\dagger \, \partial_{k_a} \mathcal{H}_{\mathrm{reg}} \Phi_n\right)}{E_n - E_m}. \tag{27}$$

Here $a = x, y$ and $\sigma_m = \mathrm{sgn} E_m$. At fixed field the microscopic spin operator has no explicit momentum derivative. For another parameter its explicit derivative must be included (Sec. S7 D). The complete response contains 80 other positive-norm and 81 negative-norm contributions. It is not obtained from an ordinary positive-spectrum perturbation formula. The norm sign enters once through completeness, not through an extra metric in the spin expectation.

At the critical M field, the positive- and negative-norm sectors share the soft and regular directions selected by magnetic mirror symmetry (Sec. S7 D of the Supplemental Material [35]). Their soft responses, +0.01786 and −0.01786 $\hbar$a, respectively, cancel within numerical resolution [Fig. 7(c)]. In the regular direction, the negative contribution of −0.01884 $\hbar$a offsets only 19% of the positive contribution of +0.09851 $\hbar$a, leaving +0.07968 $\hbar$a. The positive-norm Jacobian alone is nonsingular, whereas the full response has numerical rank one. Across the interval from −1 to +1 mT relative to the critical field, the soft responses of the positive and negative sectors change by $2.568 \times 10^{-4}$ and $-1.200 \times 10^{-5}$ $\hbar$a, respectively. The positive sector therefore supplies most of the field variation, with a slope about 21 times larger in magnitude than that of the negative sector. Figure 7(d) resolves the resulting total soft response on either side of the bifurcation. Both sector contributions are evaluated in the same microscopic eigenbasis.

The odd normal form and signed-response balance persist at the two alternative stabilization margins. The three relocated event fields span 5.30 μT, the adjacent gaps remain finite, and all 62 paired contour decisions at the alternative margins pass (Sec. S7 E). These tests preserve the site-centered symmetry.

For a smooth isolated band on the reciprocal torus, the total index of the periodic transverse-spin field vanishes over its isolated zeros, independently of the Chern number [25]. Our identified inventories, enclosing contours and partial continuations are consistent with this constraint (Sec. S8 [35]). In particular, the M-born negative-index orbit and the orbit followed backward from 16.4 T are distinct at 16 T. The observable can thus be reconstructed by interband exchange at a touching, passage of zeros through a chosen contour, or local coalescence, creation and annihilation while neighboring spectral gaps remain open.

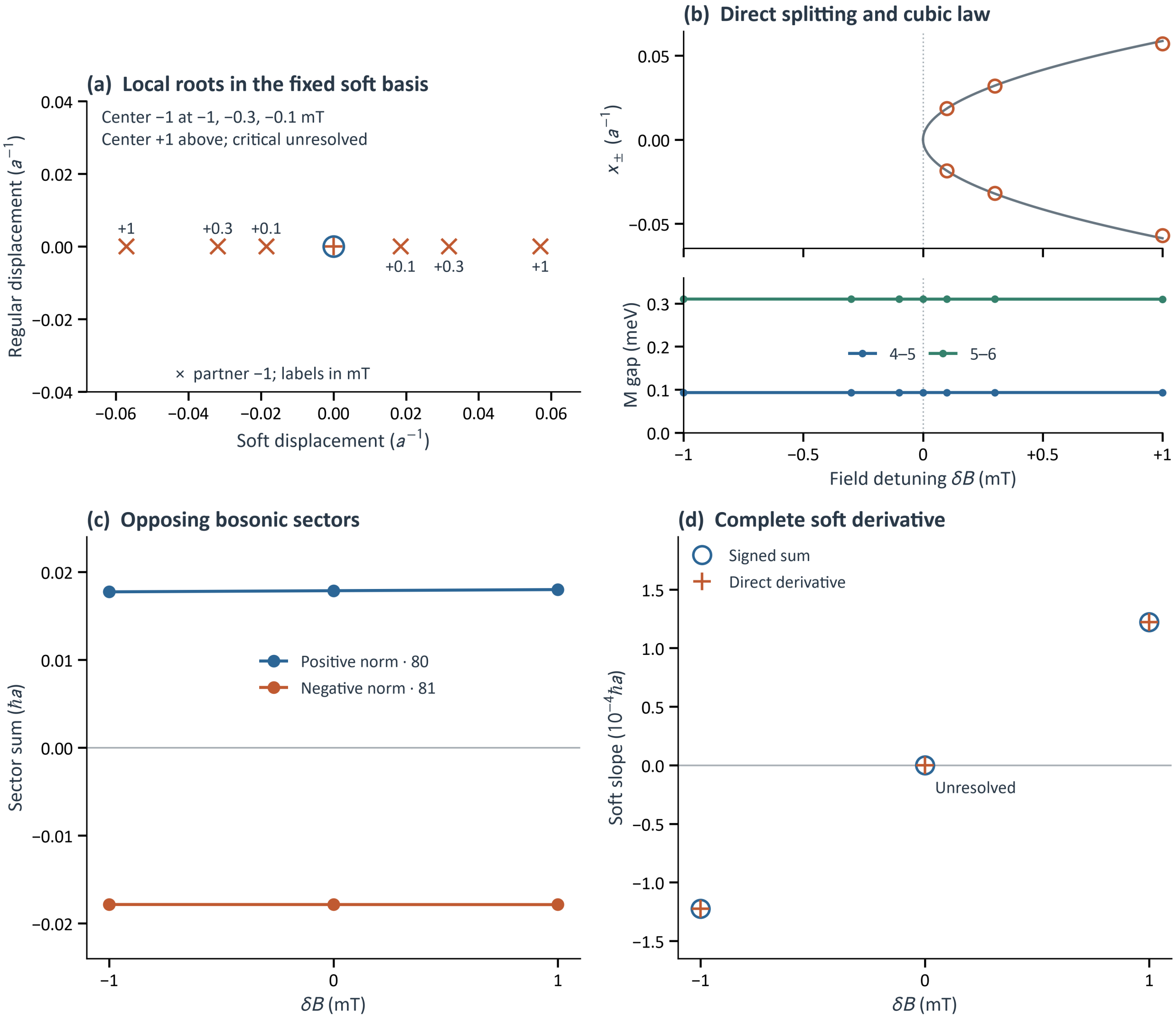

**FIG. 7. Twofold-symmetry-protected M-point spin-vortex bifurcation and signed bosonic response. (a) Direct band-5 center and partner roots at the specified detunings in local soft and regular coordinates. The center changes from −1 to +1, and two −1 partners emerge. (b) Direct partner displacements and cubic prediction at positive detuning, with the two adjacent spectral gaps evaluated at M in the lower subpanel. Both subpanels use the same signed field-detuning axis. (c) Complete positive- and negative-norm sector contributions to the soft spin derivative at the tight reference and ±1 mT. (d) Magnified total and independently differentiated spin response at the same fields. The critical residual is unresolved in sign, so no individual simple index is assigned at the critical estimate. All points refer to the original tight calculation at the baseline stabilization margin.**

# VII. Discussion and conclusions

The SkX magnons exhibit three distinct notions of topology: the winding of the underlying magnetic order, the Berry topology of magnon eigenstates, and the local indices of the transverse physical-spin expectation. The latter field is gauge invariant and periodic, with zero total index for a smooth isolated band with isolated zeros [25]. The nearly flat Tr-like bands at 11.5 T (band 4) and 16.4 T (band 5) both have zero Chern number. On the same Γ-centered contour of radius $0.320/a$, their transverse-spin windings are +1 and −5, respectively (Table S8 in Sec. S3 D of the Supplemental Material [35]). The local valley and M-point bifurcations directly demonstrate that reconstruction of the observable need not coincide with a local spectral degeneracy.

The local index law, Eq. (22), explains how a simple touching constrains the approaching spin zeros. The Berry charge supplies the orientation of the Hamiltonian map, while the projected transverse-spin geometry and the field components of the inverse rays supply independent information. Class I exchanges limiting states with equal indices, whereas Class II transfers an opposite-index pair despite a nonzero Berry charge. Our symmetry-center realizations of Class I test consistency with rotational covariance, whereas the satellite trajectories and branch assignments provide a nontrivial microscopic test. The transverse-spin windings and the assignment of the simple SkX touchings to the two transfer classes refer to the spin defined in Eq. (6). For a spin observable that includes the response of the local ordering directions (Sec. II C), the contour windings must be evaluated separately. At each simple touching, the corresponding projected spin matrices must also be used to check whether Eq. (22) applies and, if so, to determine the transfer class. The local index-transfer law itself extends to other smooth Hermitian two-level systems whenever the Hamiltonian and the two projected Hermitian observables satisfy the conditions of Sec. V A. Electronic bands with spin matrices distinct from their Hamiltonian pseudospin near a field-tuned crossing provide a natural setting. The interband migration of optical radiation zeros [33,34] illustrates a related problem, although radiative amplitudes and open-system resonances need not satisfy the assumptions of this expectation-value law.

The simultaneous reduction in Sec. IV connects the spectral and observable mechanisms. At the Tr–B inversion, the separated A mode mediates both a cubic Hamiltonian vertex and a strongly enhanced B transverse-spin coefficient. The subsequent finite-momentum change of B/A-like to Tr-like character at 13 T places the sixfold orbit of spin zeros in the weak-response region, where cancellation selectively suppresses the conventional harmonic. For the spin expectation in Eq. (6), the six off-center zeros and the +7 contour winding persist when the harmonic shift is removed. At the valleys, the momentum-dependent spin operators improve held-out spin predictions even for an unchanged Hamiltonian. Their coherence contribution grows in magnitude as the valley-center gap narrows, and its competition with the regular diagonal slope produces the gapped precursor events before the corner inversion. The off-center fold is a generic local opposite-index annihilation in that neighborhood. Thus the gapped valley events and the spectral transitions are linked by the same projected-operator geometry, rather than being unrelated phenomena.

At M, the central-index reversal and symmetric pair creation rely on twofold symmetry. The microscopic positive-norm sector supplies most of the local field variation, but its Jacobian remains nonsingular at the bifurcation. Anomalous particle–hole mixing allows negative-norm modes to cancel the positive-sector soft response, so that the complete Jacobian loses rank. This contribution is absent in the number-conserving limit. A weak generic symmetry-breaking perturbation may unfold the odd normal form into a fold and a displaced surviving zero. At M the central zero reverses index, and two partners emerge, while the valley fold annihilates an opposite-index pair. Both events conserve the local spin index while the neighboring magnon bands remain separated at the event. Neither the observable winding nor the Chern number alone determines a spin-transport coefficient [13,23–25,27].

The microscopic conclusions refer to a fixed-period, site-centered magnetic family, rather than a thermodynamically optimized phase diagram. The Tr–B inversion lies within the interval of sampled positive unshifted Γ curvature. At 13 T the unshifted matrix is also positive on the sampled full-zone mesh, and the six-zero mechanism survives removal of the harmonic shift. The A–B inversion, the satellite and corner transitions, and the gapped valley and M-point reconstructions all occur above this interval and were obtained for the stabilized site-centered reference. The higher windings at 15.7 and 16.4 T also refer to that reference. At both fields the unshifted minimum eigenvalue is negative on the sampled zone mesh (Table S3 [35]). A change of core registry can modify selection rules, notably those protecting the cubic Tr–B crossing and the pinned M zero. The alternative-margin checks establish sensitivity within the reference family, not registry independence or unshifted high-field stability. The reported narrow field intervals are model-specific. The local roots, finite contours and partial continuations establish the demonstrated mechanisms, not global isolation over arbitrary field intervals or an exhaustive vortex network.

The central role of the projected physical-spin operators in the reconstruction mechanisms identified here also suggests opportunities for probing magnon physical-spin topology through polarization-resolved spectroscopy. In particular, interband magnon transitions may provide complementary information about the microscopic spin geometry underlying the vortex reconstruction. Establishing the relationship between these topological structures and their spectroscopic signatures, together with the conditions for their experimental observation, merits a dedicated investigation.

In conclusion, the Berry charge constrains local spin-vortex exchange only in conjunction with the geometry of the projected physical-spin operators. The two exchange classes, the higher windings produced by selective microscopic cancellation, the gapped valley precursors, and the M-point bifurcation reveal complementary aspects of that geometry. The M-point bifurcation demonstrates that negative-norm modes can determine whether the transverse-spin Jacobian loses rank even when positive-norm modes dominate the field dependence of the soft response. Resolving the Hamiltonian and the physical-spin operators together is therefore essential for understanding and predicting the momentum-space spin textures of magnons in noncollinear magnets.